\documentclass[%
 aip,
 amsmath,amssymb,
 reprint,%
]{revtex4-1}
\usepackage{graphicx}% Include figure files
\usepackage{dcolumn}% Align table columns on decimal point
\usepackage{bm}% bold math
\usepackage{upgreek}
\usepackage{mathtools}
\usepackage{epsfig}
\usepackage{multirow}
\usepackage{float}
\usepackage{booktabs}
\begin{document}

\preprint{AIP/123-QED}
%\preprint{}

\title{\textbf{Thickness-dependent remnant polarization $P_{r}$ ($-P_{r}$) of LiNbO$_{3}$ thin films} 
}% 

\author{Shengbo Song}%
\affiliation{The MOE Key Laboratory of Weak-Light Nonlinear Photonics, School of Physics and TEDA Applied Physics Institute, Nankai University, Tianjin 300071, China}%

\author{Yuchen Zhang}%
\affiliation{The MOE Key Laboratory of Weak-Light Nonlinear Photonics, School of Physics and TEDA Applied Physics Institute, Nankai University, Tianjin 300071, China}%

\author{Xudong Tong}%
\affiliation{The MOE Key Laboratory of Weak-Light Nonlinear Photonics, School of Physics and TEDA Applied Physics Institute, Nankai University, Tianjin 300071, China}%

\author{Rui Yang}%
\affiliation{The MOE Key Laboratory of Weak-Light Nonlinear Photonics, School of Physics and TEDA Applied Physics Institute, Nankai University, Tianjin 300071, China}%

\author{Meiyu Liu}%
\affiliation{The MOE Key Laboratory of Weak-Light Nonlinear Photonics, School of Physics and TEDA Applied Physics Institute, Nankai University, Tianjin 300071, China}%

\author{Zhiyu Dong}%
\affiliation{The MOE Key Laboratory of Weak-Light Nonlinear Photonics, School of Physics and TEDA Applied Physics Institute, Nankai University, Tianjin 300071, China}%

\author{Feng Gao}%
\affiliation{The MOE Key Laboratory of Weak-Light Nonlinear Photonics, School of Physics and TEDA Applied Physics Institute, Nankai University, Tianjin 300071, China}%

\author{Fang Bo}%
\affiliation{The MOE Key Laboratory of Weak-Light Nonlinear Photonics, School of Physics and TEDA Applied Physics Institute, Nankai University, Tianjin 300071, China}%

\author{Jingjun Xu}%
 \affiliation{The MOE Key Laboratory of Weak-Light Nonlinear Photonics, School of Physics and TEDA Applied Physics Institute, Nankai University, Tianjin 300071, China}%

\author{Guoquan Zhang}%
\email{zhanggq@nankai.edu.cn}
\affiliation{The MOE Key Laboratory of Weak-Light Nonlinear Photonics, School of Physics and TEDA Applied Physics Institute, Nankai University, Tianjin 300071, China}%

\date{\today}

\begin{abstract}
We employed the positive-up-negative-down (PUND) measurement method and the Landau--Devonshire calculation (LDC) theory to investigate the thickness dependence of the remnant polarization $P_{r}$ ($-P_{r}$) of Z-cut congruent and 5~mol\% MgO-doped lithium niobate (LN) thin films on low-resistivity silicon substrates (Au/LN/low-resistivity Si)  with film thicknesses of 8--70~nm. Both experimental results and theoretical analysis indicate that the $P_{r}$ ($-P_{r}$) of LN thin films decreases gradually with decreasing film thickness. At a film thickness of 12~nm, the $P_{r}$ ($-P_{r}$) of both types of films remains above 30~$\mu$C/cm$^{2}$, and the films retain good retention and endurance after $4\times10^{8}$ polarization switching cycles, demonstrating their potential for the fabrication of ultrathin ferroelectric devices. At a film thickness of 8~nm, the $P_{r}$ ($-P_{r}$) drops rapidly to about 10~$\mu$C/cm$^{2}$, and the films can no longer undergo polarization switching when the film thickness is thinner than  8~nm. In addition, through theoretical calculations, we found several substrate materials that outperform low-resistivity silicon, using these materials as substrates can significantly enhance the $P_{r}$ ($-P_{r}$) of LN thin films at thicknesses below 10~nm, providing a useful reference for future material fabrication and ferroelectric device design based on LN.

\end{abstract}


\maketitle %\maketitle must follow title, authors, abstract and \pacs

Lithium niobate (LiNbO$_{3}$, LN) is an excellent ferroelectric 
material~\cite{wx1,wx2,wx3,wx4,wx5,wx6,wx7} that has shown great promise for a wide range of device applications~\cite{wx12,wx36,wx37,wx38}, including field-effect transistors (FETs)~\cite{wx39}, radio-frequency (RF) resonators~\cite{wx23}, and ferroelectric tunnel junctions 
(FTJs). In ferroelectric devices, it is generally believed that the interfacial dead layer gives rise to polydomain structures, electric fatigue, imprint effects~\cite{wx41}, and leakage current problems~\cite{wx40} in ferroelectric thin films. In FTJs, the large leakage current can directly overwhelm the normal tunneling current~\cite{wx15}. Ferroelectric thin films generally possess a critical thickness ($h_{\mathrm{eff}}$), below which the remnant polarization $P_{r}$ ($-P_{r}$) decreases rapidly and approaches zero~\cite{wx16}. The physical origins of the $h_{\mathrm{eff}}$ mainly include the dead layers of the interfacial layer, fixed interfacial dipoles, strain, and accumulation of defects~\cite{wx8,wx17,wx18,wx33,wx35}.

At present, studies on the $P_{r}$ ($-P_{r}$) of LN thin films have mainly focused on a few fabrication methods and isolated individual thicknesses. LN thin films prepared by the Pechini method~\cite{wx19} on Pt/Ti/SiO$_{2}$/Si substrates exhibited a $P_{r}$ of about 17.89~$\mu$C/cm$^{2}$. The 1~$\mu$m-thick LN thin films deposited on Si substrates by ion-beam sputtering show a polycrystalline structure~\cite{wx20}, and its $P_{r}$ is about 12~$\mu$C/cm$^{2}$. Remanent polarization of the 878 nm Z-cut LN thin film prepared on Ti/Pt/SiO$_2$/substrate by crystal ion slicing (CIS)~\cite{wx22}: $P_r \approx 58$~$\mu$C/cm$^2$ and $-P_r \approx -48$~$\mu$C/cm$^2$. Recently, L. Hurtado \textit{et al.} measured the remanent polarization of a 43-nm-thick Y-36 LN thin film (Al/Cr/LN/Cr/Al/SiO$_2$), obtaining $P_r = +58$~$\mu$C/cm$^2$ and $-P_r = -55$~$\mu$C/cm$^2$, the film also exhibits excellent endurance and retention after $10^9$ polarization switching cycles~\cite{wx23}. To the best of our knowledge, the experimental results on $P_{r}$ ($-P_{r}$) of LN thin films reported so far are scattered across different thicknesses, crystal cuts, substrates, electrodes, and measurement conditions. The evolution of the remnant polarization with film thickness has not yet been systematically investigated. It is of great necessity to investigate the thickness dependence of $P_{r}$ ($-P_{r}$) of LN thin films under a single-electrode and single-substrate configuration.

In this work, we systematically investigated the thickness dependence of $P_{r}$ ($-P_{r}$) of Z-cut congruent LN (CLN) and 5~mol\% MgO-doped LN (MgO:LN) thin films on low-resistivity silicon substrates over a thickness $h$ range of 8--70~nm. Both the experimental results and the Landau--Devonshire calculation (LDC) indicate that the remnant polarization of the two types of LN thin films decreases gradually with decreasing film thickness. At a thickness of 12~nm, the remnant polarization of both types of films remains above 30~$\mu$C/cm$^{2}$, and the films retain good endurance and retention after $4\times10^{8}$ polarization switching cycles. The film thickness of 12~nm is significantly thinner than that of the previously reported 43~nm for the Y-36 LN thin film~\cite{wx23}. Both films exhibit a critical thickness of about 8~nm, at which the
remanent polarization drops sharply to $\sim$10~$\mu$C/cm$^{2}$ and
below which polarization switching vanishes, this value agrees well
with the LDC theory predictions of $h_{\mathrm{eff}}=9.5$~nm (CLN) and
9.0~nm (MgO:LN). Moreover, through the LDC theory, we found several substrates superior to low-resistivity silicon, markedly enhancing the remanent polarization of sub 10-nm LN films. These experimental and theoretical results can guide future device design and material fabrication.

\begin{figure}[htbp]
		\centering
		\includegraphics[width=8cm]{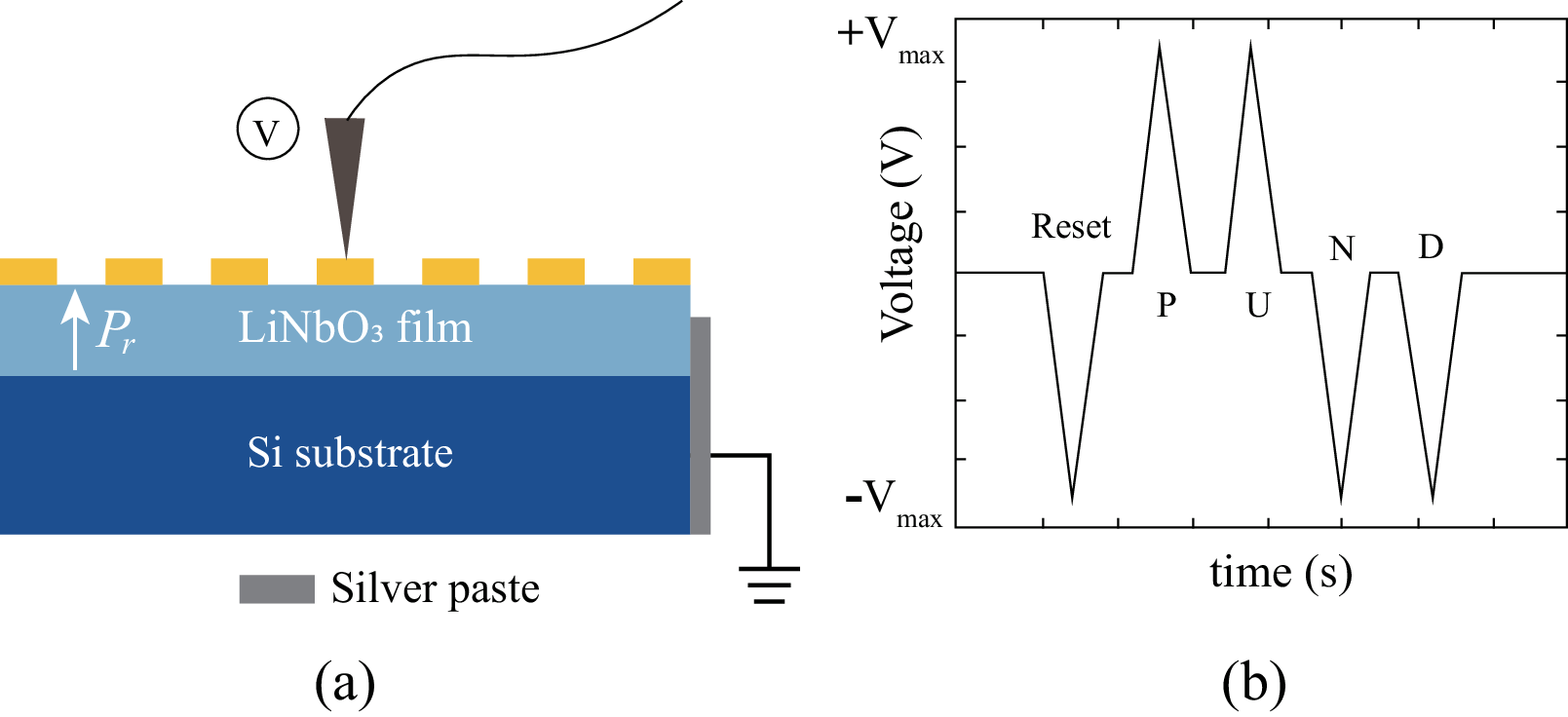}%
		\caption{(a) Schematic of the experimental setup and the structure of the tested sample. (b) Pulse sequence of the PUND measurement method.}
        \label{Fig1}
	\end{figure}

The samples studied here are single-crystal Z-cut CLN
and MgO:LN films on low resistivity Si substrates. Both samples were of the same structure: a 5 $\mu$m LN layer bonded on a 500 $\mu$m low-resistivity Si substrate with a resistivity below 0.05~$\Omega\cdot$cm. To obtain thinner LN films, the thickness of the samples was further reduced from 5~$\mu$m to 3--70~nm by chemical mechanical polishing (CMP). Compared with previously reported samples, ours exhibit higher crystalline quality and smoother surfaces~\cite{wx19,wx20,wx21,wx22}. Both were measured in the Au/LN/low-resistivity Si configuration shown in Fig.~\ref{Fig1}(a). Circular Au electrodes with a thickness of 100~nm and a radius of 40~$\mu$m were fabricated on the LN surface by ultraviolet (UV) lithography and magnetron sputtering. To eliminate the influence of leakage currents and other non-switching currents on the $P_{r}$ measurements, the positive-up-negative-down (PUND) method was employed in the experiments~\cite{wx29,wx30,wx31,wx32}. Figure~\ref{Fig1}(b) shows the voltage pulse sequence of the PUND measurement.

The detailed procedure of the PUND measurement was as follows: First, a reset pulse was applied to the sample to ensure that the polarization direction of LN was upward. Then applying the first positive pulse (P) to fully switch the domains along this direction, and the measured total current consisted of both the polarization switching current and the non-switching current; immediately afterwards, a second same positive pulse (U) was applied, during which the domains could no longer switch, so that the measured current corresponded to the non-switching current. Subtracting the current measured during the second pulse from the total current measured during the first pulse yielded the true domain switching current, from which $P_{r}$ was calculated. Subsequently, two same negative pulses (N and D) were applied following the same logic, from which $-P_{r}$ was obtained.

The remanent polarization $P_r$ ($-P_r$) was measured for Z-cut CLN
and MgO:LN films with five different thicknesses of 8, 12, 20, 50, and 70~nm. For each thickness, three sets of data were measured and their average values were taken as the measurement results. In addition to the experiments, we also employed LDC model to investigate the thickness dependence of $P_{r}$ ($-P_{r}$). This theory has been successfully applied to calculate the thickness dependence of the remnant polarization $P_{r}$ of ultrathin BaTiO$_{3}$ and BiFeO$_{3}$ films, and the theoretical results agree well with the experimental results~\cite{wx14,wx16,wx42,wx45}. Since $P_z$ of Z-cut LN is oriented only along the $\pm c$ axis, the
three dimensional LDC model reduces to one dimension:
\begin{equation}
 F({P_z}) = \tfrac{1}{2}{\alpha _z}P_z^2 + \tfrac{1}{4}{\beta _z}P_z^4 - ({E_z} + {E_d}){P_z}\, ,
  \label{eq1}
\end{equation}
where ${\alpha _z}$ and ${\beta _z}$ are the Landau coefficients of bulk LN. The top and bottom surfaces of the LN film are in contact with Au and low-resistivity silicon, respectively. The depolarization field is the sum of the contributions from both surfaces: ${E_d} =  - \frac{{{P_z}}}{{{\varepsilon _0}h}}\sum\nolimits_i {\frac{{{d_i}}}{{{\varepsilon _i}}}} $, where $d_{i}$ is calculated by the Thomas--Fermi free-electron model, ${\varepsilon _i}$ is the dielectric constant, ${\varepsilon _0}$ is the vacuum permittivity, $h$ is the film thickness, and $E_{z}=U/h$ is the applied external electric field. For Z-cut LNs, the spontaneous polarization $P_{s}$ is perpendicular to the film plane, so $P_{z}=P_{s}$. When $E_{z}=0$ in Eq.~(\ref{eq1}), the state is exactly the remnant state after
the removal of the external field, and the result calculated from
Eq.~(\ref{eq1}) corresponds exactly to the experimentally measured remnant
polarization $P_{r}$ ($-P_{r}$). Through the calculation, the dependence of $P_{r}$ ($-P_{r}$) on the film thickness $h$ can be obtained as:
\begin{equation}
\pm {P_r} (h) =  \pm {P_{\max }}\sqrt {1 - \frac{{{h_{eff}}}}{h}} , 
\label{eq2}
\end{equation}
with
${h_{eff}} = \frac{{\sum\nolimits_i {{d_i}/{\varepsilon _i}} }}{{{\varepsilon _0}\left| {{\alpha _z}} \right|}}$ 
being the critical thickness for the existence of
ferroelectricity in the thin film~\cite{wx14,wx42}, and $P_{r}$ and $-P_{r}$ at the same thickness have equal absolute values.
\begin{figure*}[htbp]
		\centering
		\includegraphics[width=16cm]{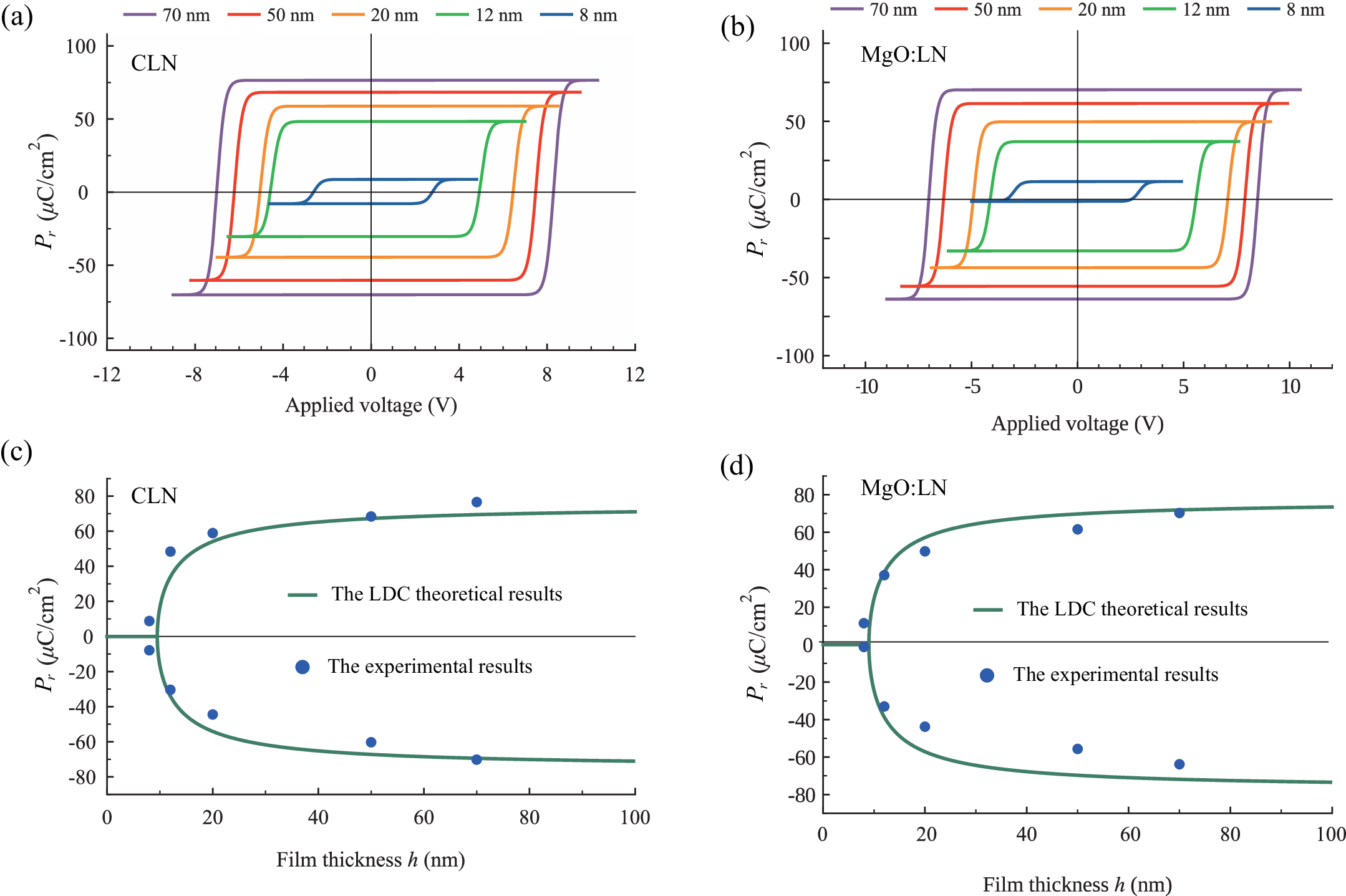}%
		\caption{(a) and (b) Hysteresis loops plotted from the experimental results. (c) and (d) compare the experimental $P_{r}$ ($-P_{r}$) with the LDC theory calculations.}
        \label{Fig2}
	\end{figure*}

Figures~\ref{Fig2}(a) and~\ref{Fig2}(b) show the hysteresis loops plotted from the experimental results, together with the corresponding
polarization-switching voltages $E_{+}$ and $E_{-}$.
Figures~\ref{Fig2}(c) and~\ref{Fig2}(d) compare the experimental results of $P_{r}$
($-P_{r}$) for CLN and MgO:LN with the corresponding values calculated
using LDC theory. As shown in Fig.~\ref{Fig2}, at a thickness of
approximately 70~nm, CLN exhibits $P_{r}=76.6$~$\mu$C/cm$^{2}$ and
$-P_{r}=-70.2$~$\mu$C/cm$^{2}$. The magnitudes of $P_{r}$ and $-P_{r}$
of the film are close to those of the bulk material
(70--85~$\mu$C/cm$^{2}$)~\cite{wx23}. For MgO:LN at 70~nm,
$P_{r}=70.3$~$\mu$C/cm$^{2}$ and $-P_{r}=-63.9$~$\mu$C/cm$^{2}$;
the magnitude of $-P_{r}$ is slightly smaller than the bulk value.
For both CLN and
MgO:LN, $P_{r}$, $-P_{r}$, and the corresponding polarization-switching voltages $E_{+}$ and $E_{-}$ progressively decrease in magnitude with decreasing film thickness. 
At a thickness of 12~nm, their absolute values remain greater than
30~$\mu$C/cm$^{2}$ for both materials. When the thickness is reduced to 8~nm, CLN exhibits $P_{r}=8.8$~$\mu$C/cm$^{2}$ and
$-P_{r}=-7.9$~$\mu$C/cm$^{2}$, whereas MgO:LN exhibits
$P_{r}=11.5$~$\mu$C/cm$^{2}$ and $-P_{r}=-1.3$~$\mu$C/cm$^{2}$,
indicating a rapid decrease in the remanent polarization at this
thickness. When the film thickness is reduced further,
polarization-switching currents can no longer be detected upon
application of the voltage; instead, a large leakage current is
observed. Therefore, the critical ferroelectric thicknesses of CLN and MgO:LN films on low-resistivity Si substrates are both estimated to be approximately $h_{\mathrm{eff}}\approx8$~nm. In comparison, the critical thicknesses calculated using the LDC model are $h_{\mathrm{eff}}=9.5$~nm for CLN and $h_{\mathrm{eff}}=9.0$~nm for MgO:LN, respectively. The experimentally determined $h_{\mathrm{eff}}$ therefore agrees reasonably well with the theoretical predictions. 

As shown in Fig.~\ref{Fig2}, the experimentally measured $P_{r}$ and
$-P_{r}$ of CLN, as well as $P_{r}$ of MgO:LN, are generally close to
the corresponding theoretical values, whereas the magnitude of $-P_{r}$
of MgO:LN is slightly smaller than its theoretical value. Overall, the
thickness dependences of the experimentally measured $P_{r}$ ($-P_{r}$)
for both CLN and MgO:LN are in general consistent with the theoretical
calculations. A previous study on BaTiO$_{3}$ thin films with thicknesses of 3--30~nm found that $P_{r}$ decreases gradually with decreasing film thickness, and at $h=3.2$~nm the measured current was dominated by the leakage current and no polarization switching current could be detected, which is consistent with the theoretically calculated critical thickness of $h_{\mathrm{eff}}=3$~nm~\cite{wx16}. Although these are different ferroelectric materials, their thickness dependences of $P_{r}$ are similar.

\begin{figure*}[htbp]
		\centering
		\includegraphics[width=17cm]{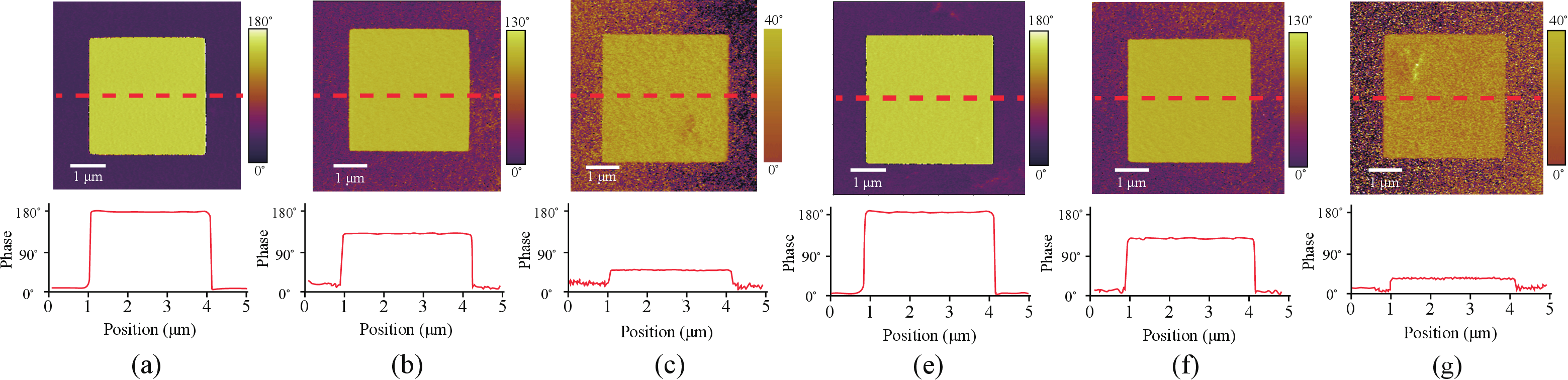}%
		\caption{PFM phase images (top row) and relative phase-difference profiles
between inverted and non-inverted domains (second row) for (a)--(c)
CLN and (e)--(g) MgO:LN films with thicknesses of 20, 12 and 8~nm,
respectively. Relative phase-difference profiles were taken along the red dashed lines.}
        \label{Fig3}
	\end{figure*}

In addition to the $P_{r}$ measurements, we also employed PFM~\cite{wx7,wx14,wx23} to characterize the thickness dependence of the ferroelectricity of the 8, 12, and 20 nm CLN and MgO:LN thin films. We applied a +10 V voltage to the region of $3.5\times3.5$~$\mu$m$^{2}$ in the center as shown in Fig.~\ref{Fig3} to completely reverse the domain, and then measured its PFM phase diagram. For CLN, as can be seen from Fig.~\ref{Fig3}(a), at a thickness of about 20~nm, the phase difference between the switched and unswitched regions is $180^{\circ}$. For the LN thin films with thicknesses greater than 20~nm, the phase difference between the switched and unswitched regions is similar, and their PFM phase images are not discussed further here. At a thickness of 12~nm, the PFM piezoelectric response is weaker than that of the LN
films with thicknesses larger than 20 nm, and the phase difference is about $122^{\circ}$. Furthermore, at a thickness of about 8~nm, the phase difference is only about $30^{\circ}$, which is already quite small. For MgO:LN, as shown in Figs.~\ref{Fig3}(e), \ref{Fig3}(f) and~\ref{Fig3}(g), the PFM phase differences at film thicknesses of 20, 12 and 8~nm are approximately $180^\circ$, $121^\circ$ and $19^\circ$, respectively. The variation trend of the PFM phase difference with film thickness is consistent with the decreasing trend of the remnant polarization $P_r$ ($-P_r$) with decreasing film thickness, indicating that the piezoelectric effect and the ferroelectricity of LN films  degrade gradually as the film thickness decreases.

For ferroelectric devices, the retention and endurance of LN thin films are of crucial importance~\cite{wx23,wx43,wx44}. Retention refers to the ability of the domains to maintain the switched state after the domains are switched. Retention measurements mainly involve two states: the Same State (SS) and the Opposite State  (OS)~\cite{wx23,wx43}. The SS state contains  the $+$SS and $-$SS states. When measuring the SS state, a triangular-wave voltage is first applied to switch the domain, and after a certain time interval, two same triangular-wave voltages are applied to measure the remnant polarization. For the SS state, the two subsequently applied voltages theoretically cannot switch the domains, so the measured $P_{r}$ ($-P_{r}$) should be zero. The OS state contains the $+$OS and $-$OS states. When measuring  the OS state, a triangular-wave voltage is first applied to switch the domain, and after a certain time interval, two opposite triangular-wave voltages are applied to switch the domains and measure the remnant polarization. For the OS state, the two subsequently applied  voltages should theoretically be able to switch the domains, so a complete polarization switching signal should be measured.

\begin{figure}[htbp]
		\centering
		\includegraphics[width=8cm]{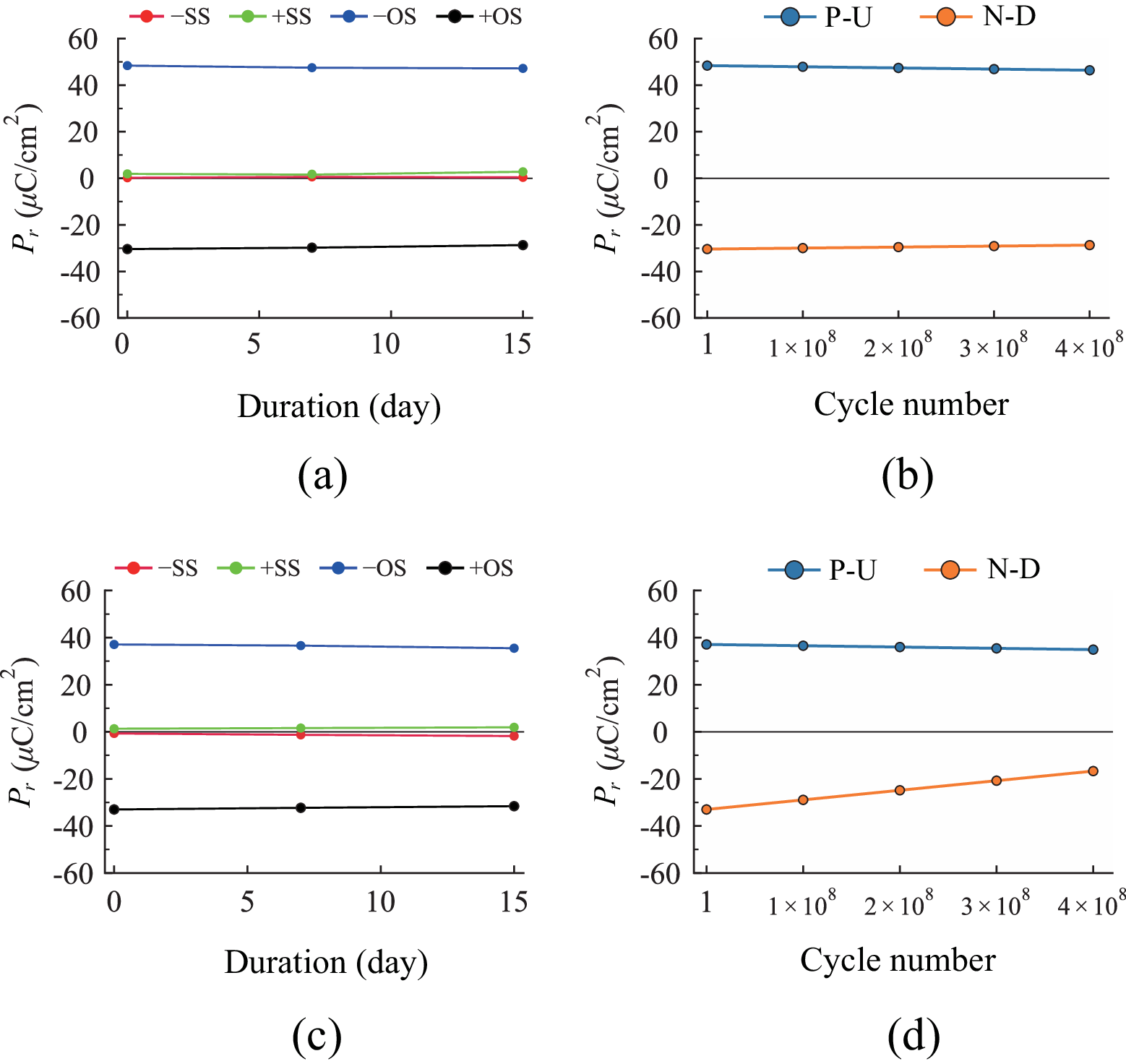}%
		\caption{(a) Retention and (b) endurance measurements of the 12~nm-thick CLN film. (c) Retention and (d) endurance measurements of the 12~nm-thick MgO:LN film.}
        \label{Fig4}
	\end{figure}

The 12~nm-thick CLN and MgO:LN thin films possess a relatively large $P_r$ $(-P_r)$, while the required domain switching voltage is relatively small, which is very important for device miniaturization and low power consumption. The retention measurement was carried out at the time intervals of 30 s, 7 days and 15 days. The retention measurement of the CLN is shown in Fig.~\ref{Fig4}(a). For the SS state, the values of $P_{r}$($-P_{r}$) measured after the three time intervals are all close to zero. This indicates that the device exhibits good retention in the SS state. 
For the OS state, the minimum values of $P_{r}$ and $-P_{r}$ measured
at three different time intervals are 47.2~$\mu$C/cm$^{2}$ and
$-28.7$~$\mu$C/cm$^{2}$, respectively, only slightly lower than
$P_{r}=48.4$~$\mu$C/cm$^{2}$ and $-P_{r}=-30.4$~$\mu$C/cm$^{2}$.
This indicates that the device exhibits good retention in the OS state.
On the other hand, endurance refers to the ability of the domains to maintain their remnant polarization $P_{r}$ ($-P_{r}$) after a certain number of switching cycles. The experimental results of CLN are shown in Fig.~\ref{Fig4}(b). In the experiment, a $\pm5$ V triangular-wave voltage was applied to the 12~nm-thick CLN thin film for $4\times10^{8}$ domain switching cycles, and the measured $P_{r}$ and $-P_{r}$ after full cyclings are 46.4~$\mu$C/cm$^{2}$ and $-27.9$~$\mu$C/cm$^{2}$, respectively. One notes that $P_{r}$ and $-P_{r}$ decrease only slightly. From Fig.~\ref{Fig4}(c), it can be seen that the 12~nm-thick MgO:LN film also exhibits good retention. The endurance measurement of the 12~nm-thick MgO:LN film after $4\times10^{8}$ polarization-switching cycles is shown in
Fig.~\ref{Fig4}(d). After cycling, the measured $P_{r}$ is 34.9~$\mu$C/cm$^{2}$, which decreases slightly in comparison with $P_{r}=37.1$~$\mu$C/cm$^{2}$ before cycling, whereas $-P_{r}$ is $-16.7$~$\mu$C/cm$^{2}$, which drops by about a half as compared with $-P_{r}=-33.0$~$\mu$C/cm$^{2}$ before cycling, indicating that its endurance is inferior to that of the 12~nm-thick CLN film. Compared with the previously reported 43~nm Y-36 LN films~\cite{wx23}, the thickness of the LN thin film is significantly reduced. Since ultrathin ferroelectric films can enhance the quantum tunneling probability of electrons, they are crucial for the fabrication of FTJ devices~\cite{wx7}.

\begin{table}[htbp]
\centering
\caption{\label{Tab1}Theoretical $P_{r}$ amplitudes ($\mu$C/cm$^{2}$) calculated by the LDC theory for CLN and MgO:LN with four different substrates at film thicknesses of 5, 8, 12 and 20~nm, respectively.}
\begin{ruledtabular}
\begin{tabular}{l|c|c|c|c|c}
\multirow{2}{*}{Sample structure} & \multirow{2}{*}{$h_{\mathrm{eff}}$ (nm)} & \multicolumn{4}{c}{Theoretical $P_{r}$ ($\mu$C/cm$^{2}$)} \\
\cline{3-6}
 &  & 5~nm & 8~nm & 12~nm & 20~nm \\
\hline
Au/CLN/Au        & 3.3 & 44.1 & 57.5 & 63.7 & 68.3 \\
Au/MgO:LN/Au     & 3.1 & 47.9 & 60.5 & 66.4 & 70.8 \\
Au/CLN/SRO       & 4.3 & 28.6 & 51.0 & 59.9 & 66.2 \\
Au/MgO:LN/SRO    & 4.0 & 34.2 & 54.3 & 62.8 & 68.8 \\
Au/CLN/Si        & 9.5 & 0    & 0    & 33.8 & 54.0 \\
Au/MgO:LN/Si     & 9.0 & 0    & 0    & 38.6 & 57.1 \\
Au/CLN/Nb:STO    & 2.5 & 52.5 & 61.8 & 66.4 & 69.8 \\
Au/MgO:LN/Nb:STO & 2.4 & 55.8 & 64.5 & 68.9 & 72.3 \\
\end{tabular}
\end{ruledtabular}
\end{table}
Previous studies have shown that the substrate and the surface electrode of a ferroelectric determine the resulting interfacial dead layer~\cite{wx15}. We selected four materials, namely Au, SrRuO$_{3}$ (SRO), low-resistivity Si, and Nb-doped SrTiO$_{3}$ (Nb:STO, 0.7~wt\%), as the substrates for LN, with Au being uniformly the top electrode. We then employed the LDC theory to calculate the dependence of the remnant polarization on film thickness for the Z-cut congruent and 5~mol\% MgO-doped LN thin films under different substrate conditions. The calculation results are listed in Table~\ref{Tab1}. One sees from Table~\ref{Tab1} that the best substrate material for LN is Nb:STO (0.7~wt\%), the second is Au, while the low-resistivity Si gives the worst performance as the LN substrate. When Nb:STO (0.7~wt\%) is used as the substrate and Au as the top electrode, the $h_{\mathrm{eff}}$ values of the CLN and MgO:LN films are 2.5~nm and 2.4~nm, respectively. As compared with the low-resistivity Si substrate, using Nb:STO (0.7~wt\%) as the substrate can significantly reduce the $h_{\mathrm{eff}}$ of
the LN thin film, which corresponds to a thickness of only about two unit cells. Even when the film thickness is only 5~nm, the remnant polarization still exceeds 50~$\mu$C/cm$^{2}$, which is comparable to that of the 20~nm-thick LN thin film on the low-resistivity Si substrate. Such an ultrathin thickness combined with a large remnant polarization is of crucial importance for LN-based ferroelectric devices. These results can provide a theoretical reference for the subsequent fabrication of ferroelectric samples and devices.

In summary, through both experimental and theoretical
investigations, we quantitatively provided the thickness dependence of $P_{r}$ and $-P_{r}$ of Z-cut CLN and MgO:LN films.

\begin{acknowledgments}
This work is supported by the National Key Research and Development Program of China (Grant No. 2022YFA1404604), the National Natural Science Foundation of China (NSFC) (Grant No. 12134007), and the Higher Education Discipline Innovation Project (Grant No. B23045).
\end{acknowledgments}

\section*{AUTHOR DECLARATIONS}
\vspace{-1em} 

\noindent
{\sffamily\bfseries\fontsize{10}{12}\selectfont Conflict of Interest\par}
\vspace{6pt}

The authors have no conflicts to disclose.

\section*{Data Availability}

Data may be obtained from the authors upon reasonable request.

%\bibliography{aipsamp}% Produces the bibliography via BibTeX.

%

\end{document}